\documentclass[twocolumn]{aastex63}
\usepackage{amsmath}
\usepackage{gensymb}
\usepackage{float}
\usepackage{booktabs}
\usepackage[title, titletoc]{appendix} 
\usepackage{xcolor}
\usepackage{verbatim}
\submitjournal{ApJ}

\graphicspath{{./}}

\begin{document}

\title{Infrared atmospheric heating hampers the habitability of M star planets}

\correspondingauthor{Ryan Boukrouche}
\email{r.boukrouche@soton.ac.uk}

\author[0000-0002-5728-5129]{Ryan Boukrouche}
\affiliation{Department of Physics and Astronomy, University of Southampton, UK}
\affiliation{Bolin Centre for Climate Research, Stockholm University, Sweden}

\author[0000-0002-5507-9209]{Rodrigo Caballero}
\affiliation{Department of Meteorology, Stockholm University, Sweden}
\affiliation{Bolin Centre for Climate Research, Stockholm University, Sweden}

\author[0000-0002-3724-5728]{Neil T. Lewis}
\affiliation{Department of Mathematics and Statistics, University of Exeter, UK}

\begin{abstract}

M stars host a majority of currently characterizable exoplanets, and these systems will feature among the first targets of the next observatories aimed at small temperate planets. Their climate dynamics warrant a thorough investigation in preparation for these upcoming capabilities. 

Here we present a suite of three-dimensional global climate model simulations exploring the impact of the spectral energy distribution of the host star on the climate of tidally locked exoplanets around M stars up to the onset of the runaway greenhouse effect. We supplement these with equivalent simulations with the stellar spectrum of a G star, to isolate the influence of the stellar spectrum on climate.

The extra infrared contribution from an M star hampers habitability relative to a G star. Infrared absorption amplifies the static stability of the atmosphere and inhibits convective heat transport, resulting in a state of radiative-advective equilibrium around M stars. The dayside of G star planets, on the other hand, remains in advective-convective equilibrium with higher planetary albedo and cooler surface temperatures, yielding a runaway threshold higher by 230-300 Wm$^{-2}$. 

We identify a dynamical transition which shuts off the global overturning circulation at instellations much lower than the runaway threshold for both stellar types explored. This prevents the circulation's descending branch from drying the nightside and allows clouds to accumulate. This increases surface temperatures and hampers habitability even though the planet is still in its theoretical habitable zone.   

\end{abstract}


\section{Introduction} \label{sec:intro}

With our current observational capabilities, the search for habitable planets is mostly constrained to planets orbiting M stars with short orbital periods. This environment presents various challenges to sustaining habitable surface conditions. For instance, while the quiescent stellar emission of Far UV (FUV) and Extreme UV (XUV) radiation alone may not drive substantial hydrodynamic escape, flaring can accelerate this process and potentially be enough to strip away a planet's atmosphere \citep{do2025impact}. In addition, temperate planets orbiting M stars are likely tidally locked or slowly rotating, which has an impact on their emergent climate dynamics. For example, it has been shown in the context of pure steam atmospheres that dayside cloud formation can be hampered by heating from high amounts of water vapor absorption, in which case the nightside becomes covered by clouds, decreasing the planet's ability to cool to space \citep{turbet2021day}. However, the dayside of the planet may instead feature sustained dayside cloud formation through vigorous moist convection, which would act like a reflective shield \citep{yang2013stabilizing} shifting the inner edge of the habitable zone further inward and broadening it as long as the rotation rate stays below 10 Earth days \citep{kumar2016inner}.
 
Previous studies have shown that the spectral energy distribution (SED) of the host star can impact the habitability of a given planet. For example, \cite{shields2013effect} found that F, G, and M stars yield different thresholds for the transition to a snowball climate state due to a stronger absorption of longer-wavelength radiation by icy surfaces, water vapor, and CO$_2$ when switching to cooler stars.
\cite{yang2013stabilizing} suggested that the habitable zone around M stars could be widened by dayside convection producing thick clouds shielding the planet from excess irradiation. They also found that planets orbiting K stars have a higher planetary albedo and lower surface temperatures than M star planets.
\cite{yang2019simulations} showed that tidally locked planets around M stars feature both direct warming from decreased planetary albedo and indirect warming from increased high-altitude relative humidity. \cite{eager2020implications} looked at the effect of the direct warming from infrared absorption, showing an increase in stability against convection leading to a smaller dayside cloud coverage and warmer surface temperatures. 

Here, we investigate in more detail the climate dynamics of tidally locked planets orbiting M stars and their interplay with clouds across a wide range of incident stellar fluxes (instellations). In particular, how does the spectral distribution of the starlight affect the climate state as it approaches the runaway greenhouse threshold, and how does this distribution interact with the tidally-locked dynamics? We address this point by comparing with simulations using identical parameters except for the stellar spectrum, which is that of a G star. The range of instellations explored here is small compared to the tidal locking boundary around G stars, meaning that the planets simulated by these G star simulations would not ordinarily be tidally locked. However, they will be useful as a pedagogical tool to illuminate the dynamics of the M star simulations. We take inspiration from the non-transiting planet Teegarden's Star b in the context of the planned efforts to search and characterize Earth analogs with the next generation of direct imaging observatories including LIFE \cite{quanz2022large}, HWO \cite{vaughan2023chasing}, and ELT-PCS \citep{kasper2021pcs}. Teegarden's Star b in particular will be an optimal target for LIFE. It will not be resolvable by HWO because its orbital radius of 0.0259 AU is too small, however about 26\% of the known planets detectable by LIFE within 20 pc will also be accessible by HWO \citep{carrion2023large}. We present the results of a suite of simulations performed with a 3D global climate model which explore the climate regimes that we can expect from the difference in spectral energy distribution as instellation increases. The aim of this study is to conduct a detailed analysis of the climate and atmospheric dynamics of tidally locked planets that are close to the runaway threshold. The role of clouds in the evolution toward runaway warming is emphasized.

In Sect. \ref{sec:methods} we describe the tools used for the modeling and the parameters used. We present results in Sect. \ref{sec:results}. We discuss the significance of the results in Sect. \ref{sec:discussion} and conclude in Sect. \ref{sec:conclusion}.

\section{Methods} \label{sec:methods} 

\begin{figure}[t]
\centering
\includegraphics[width=0.49\textwidth]{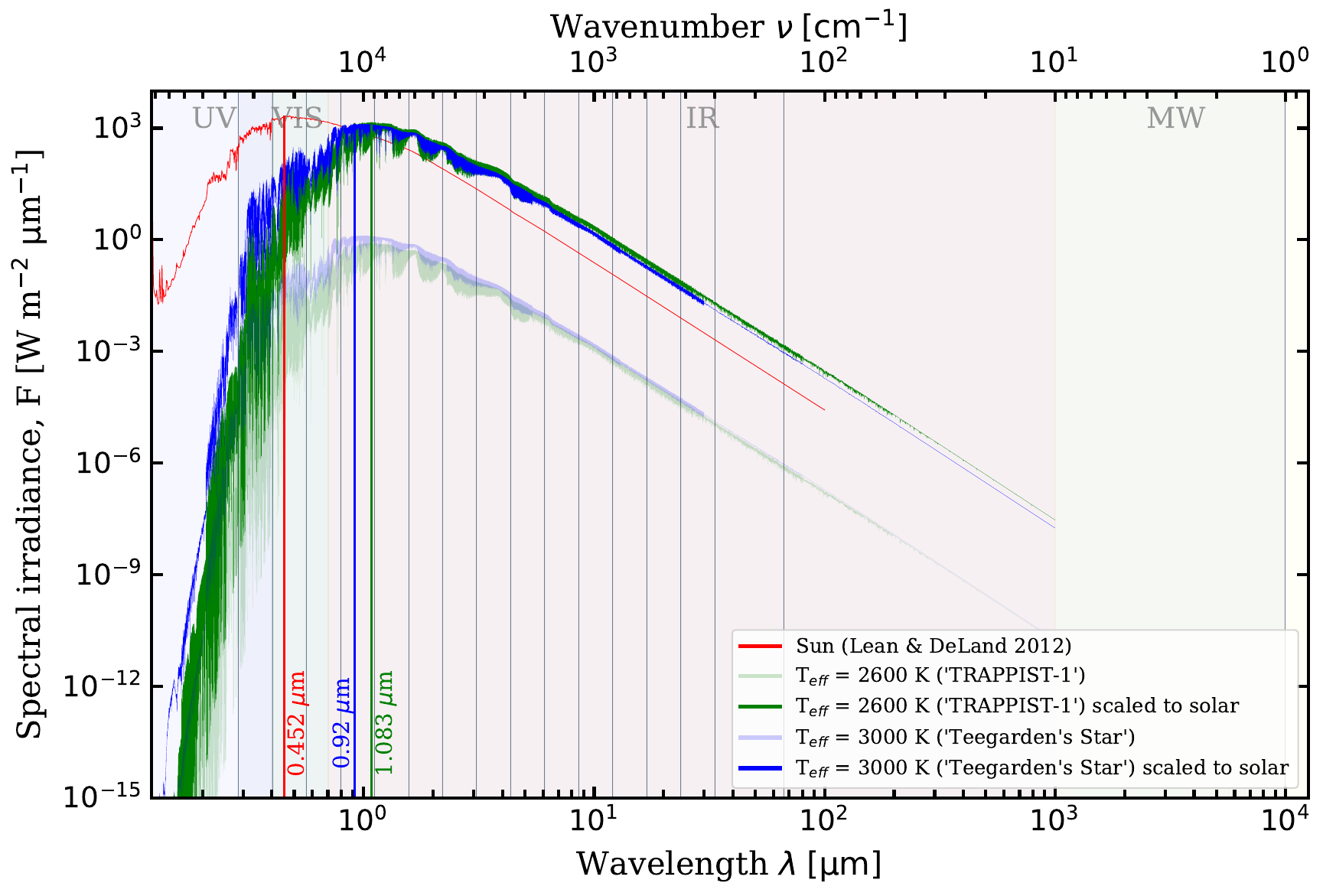} 
\caption{Irradiance of the Sun, TRAPPIST-1, and Teegarden's Star at 1 AU. The edges of the 16 spectral bands used by \textsc{socrates} are shown as black vertical lines. The peaks of the spectra are shown with green, blue, and red vertical lines. The spectra scaled to solar are the actual spectra scaled so that their integral is equal to that of the solar spectrum.}
\label{fig:irradiance}
\end{figure}

We used the three-dimensional idealized global climate model Isca \citep{vallis2018isca}, which is being developed and maintained at the University of Exeter, UK. It accounts for dynamics, large-scale condensation, convection, dry processes in the boundary layer including diffusion, diagnostic water clouds, and real-gas radiation using \textsc{socrates} \citep{edwards1996socrates}. We use two M star photospheric spectra from the BT-Settl model grid hosted by the Spanish Virtual Observatory. They use an effective temperature of 2600 K, corresponding to TRAPPIST-1, and 3000 K representing Teegarden's Star. We also use the spectrum of the Sun according to \cite{lean2012does} for our G star cases. All three spectra are shown together on Figure \ref{fig:irradiance}, where the M star spectra are shown both at their actual irradiance level and scaled so that their integral is equal to the solar spectrum integral to illustrate the fact that M stars have a spectral energy distribution (SED) with a larger contribution in the infrared as well as a peak located at a longer wavelength compared to the solar SED.

We performed a series of simulations varying the instellation using all three stellar spectra. All runs are initialized at the same surface temperature of 285 K. We explored two values for the surface albedo bounding a range of plausible scenarios. The first one, 0.3, represents a land-dominated surface. The other one, 0.07, represents a water-dominated surface. We considered cases that include an ozone layer with an Earth-like abundance and horizontal structure. \cite{yates2020ozone} showed that around Proxima Centauri, a resilient ozone layer on both the dayside and nightside is possible, which implies an even higher probability for Teegarden's Star since it is more quiescent than other stars of its type \citep{dreizler2024teegarden}. The choice of M star spectrum (e.g. TRAPPIST-1 vs. Teegarden's Star), surface albedo and the inclusion of an ozone layer did not change the conclusions of this study however, so for the sake of simplicity, the series of simulations shown here use the stellar spectrum of Teegarden's Star, a surface albedo of 0.07, and exclude ozone. A more detailed description of the model and its validation can be found in \cite{boukrouche2025near}. There is one difference between the set-up used here and that of \citet{boukrouche2025near}; in \citet{boukrouche2025near} we used a cloud scheme that assumes a linear relationship between between relative humidity and cloud fraction, whereas in this study, we use a scheme with square root relationship, based on \cite{sundqvist1989condensation}. In the scheme used in this study, the mean cloudiness is generally higher for a given relative humidity, but it increases more slowly in response to an increase in relative humidity.

\section{Results} \label{sec:results}

In section \ref{section0}, we start by presenting the trends obtained from the sweeps over incident stellar radiation (ISR) performed for the G star and the M star. In section \ref{section1}, we zoom in on the lowest instellation value explored in the sweep, ISR=1300 Wm$^{-2}$ which corresponds to a global mean value of 325 Wm$^{-2}$, to explain in more detail the impact of the stellar energy distribution. This instellation yields a temperate climate around both a G or M star, using the linear or Sundqvist cloud scheme, and using a surface albedo of 0.07 or 0.3. For reference, the instellations of TRAPPIST-1e, Proxima b, Teegarden's Star b, and TRAPPIST-1d are respectively, according to their latest measurements: 880 \citep{agol2021refining}, 908 \citep{mascareno2025diving}, 1481 \citep{dreizler2024teegarden} and 1514 Wm$^{-2}$ \citep{piaulet2025strict}. In section \ref{section2}, we explore the evolution of the climate as we increase the instellation up to and beyond the runaway instellation threshold. 

\subsection{Overview}\label{section0}
\begin{figure*}[htb]
\centering
\includegraphics[width=1.0\textwidth]{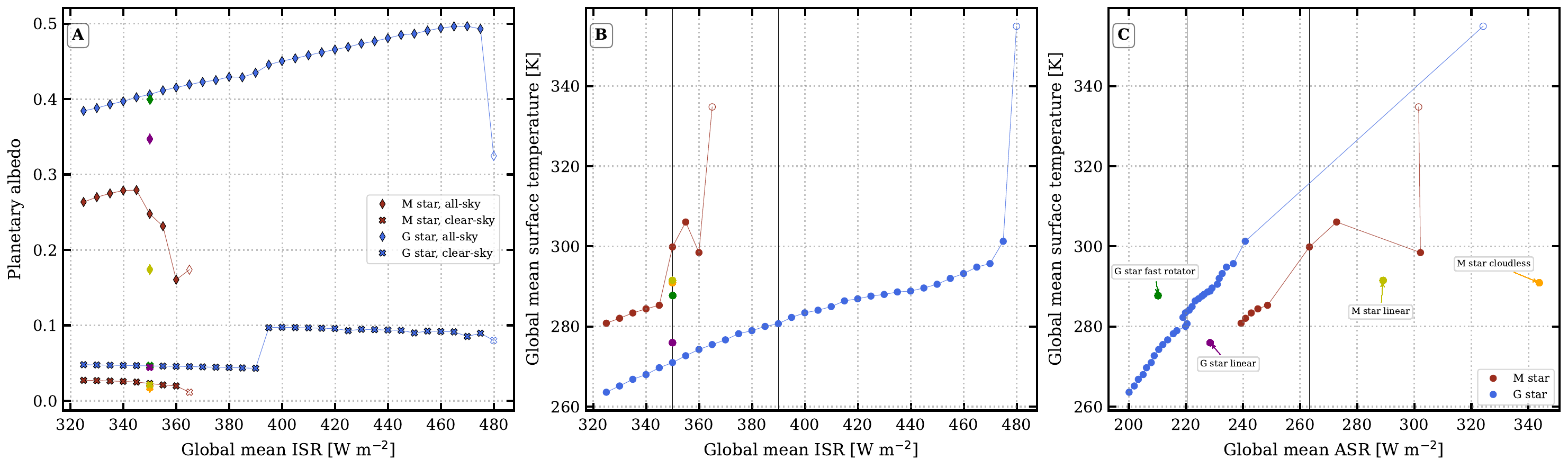} 
\caption{\textbf{(A)} Planetary albedo as a function of instellation for all converged simulations. The orange markers correspond to a separate M star simulation where clouds were turned off. The green markers feature another separate G star simulation with clouds turned on but using an Earth-like rotation rate. The purple and yellow markers belong to the series of simulations using a linear cloud parameterization. The empty markers are the first simulations that experienced a runaway greenhouse effect. \textbf{(B)} All-sky global mean surface temperature as a function of global mean incident stellar radiation and \textbf{(C)} absorbed stellar radiation. The vertical lines indicate where the transition from strong to weak overturning circulation occurs.}
\label{fig:palbedo_vs_ISR}
\end{figure*}

This subsection presents the global mean outputs from all 3D simulations performed which reached top-of-atmosphere radiative equilibrium. Figure \ref{fig:palbedo_vs_ISR}A shows the global mean all-sky and clear-sky planetary albedo of all simulations as a function of global mean instellation. We also included with empty markers the first simulation in each case which experienced a runaway greenhouse effect, which is reached between 360 and 365 Wm$^{-2}$ for the M star and between 475 and 480 Wm$^{-2}$ for the G star. The first-order control on the planet's global energy budget is provided by the all-sky planetary albedo, which sets the fraction of incoming stellar energy that is reflected or absorbed by the atmosphere and clouds. The clear-sky albedo represents the planetary albedo in the absence of clouds, allowing the cloud contribution to be isolated.

As we increase the instellation, the planetary albedo stays much smaller around the M star and decreases above 350 Wm$^{-2}$. Its evolution with instellation is driven both by the increasing absorption of stellar infrared radiation by the M star planet atmosphere and the evolution of the cloud cover. Around the M star the clear-sky albedo is lower, a symptom of the extra absorption of infrared radiation which contributes to a much lower global mean albedo compared to the G star. 

The clear-sky albedo starts around 0.048 and 0.027 for the G star and M star respectively. The increase in clear-sky albedo around the G star between ISR = 390 and 395 Wm$^{-2}$ is due to an increase in outgoing shortwave radiation on the dayside caused by a collapse of the global overturning circulation explored in Section \ref{section2}.

Figure \ref{fig:palbedo_vs_ISR}B shows the global mean surface temperature as a function of the global mean incoming stellar radiation and absorbed stellar radiation. In our simulations, the runaway threshold lies at 477.5 Wm$^{-2}$ for the G star SED and 365 Wm$^{-2}$ for the M star SED. Our results broadly agree with Fig. 6 of \cite{yang2019simulations}. The greater cloudiness and albedo in the G star case puts the runaway threshold over 100 Wm$^{-2}$ above the M star case, in agreement with the cloud shielding idea. The surface temperature of the M star planet is systematically higher than for the G star planet at the same instellation due to the lower albedo. Plotted as a function of absorbed stellar radiation (ASR) instead, the surface temperatures associated with the two stellar spectra varies linearly with slightly different slopes until we approach the runaway greenhouse threshold. The clear-sky trends (not shown) qualitatively align with Fig. 6c of \cite{yang2019simulations} where at a given ASR, a G star planet has a lower global mean surface temperature than an M star planet. Our results show a larger temperature difference between the M star and G star trends. Clouds reduce the ASR by scattering stellar radiation. As shown in panels B and C of Figure \ref{fig:palbedo_vs_ISR}, this scattering is more effective around a G star than an M star, resulting in a smaller ASR for a given global mean surface temperature. This is consistent with the higher cloud albedo seen in Figure \ref{fig:palbedo_vs_ISR}\textbf{A}. In other words, for a given ASR, the climate of an M star planet is colder and can output the same outgoing longwave radiation (OLR) as a G star planet despite its lower surface temperature. This means that the clouds on the M star planet have a weaker greenhouse effect.

Going up to the runaway threshold, the ASR of the G star planet only increases by about 10 Wm$^{-2}$ from next-to-last to last stable simulation. The ASR of the M star planet increases by more than 30 Wm$^{-2}$ by comparison, yielding the outlier seen around ASR=300 Wm$^{-2}$.

Teegarden's Star b would correspond to a planet orbiting an M star with a global mean ISR of approximately 370 Wm$^{-2}$; in the parameter sweep presented here, this resides just beyond the runaway greenhouse threshold. This result is in contrast with our previous study \citep{boukrouche2025near}, which found Teegarden's Star b to be near the runaway greenhouse threshold, yet still habitable. This is due to the difference in cloud scheme used in the model set-up for this study versus that in \citet{boukrouche2025near} In Figure \ref{fig:palbedo_vs_ISR}, a simulation using the linear scheme is shown only at ISR = 1400 Wm$^{-2}$ corresponding to a global mean of 350 Wm$^{-2}$ to avoid overcrowding the figure; a full comparison between the simulations which used the linear cloud scheme and those using the Sundqvist scheme is shown on Figure \ref{fig:appx1}. This comparison shows that cloudiness is smaller using the linear scheme compared to the Sundqvist scheme around both the G and M stars. However, the effect this has on climate depends on the host star SED. In particular, the Sundqvist scheme pushes the runaway threshold up by about 120 Wm$^{-2}$ in the case of the G star, while for the M star it is brought down by 60 Wm$^{-2}$. This indicates that clouds differ in their impact depending on the spectral energy distribution of the host star (we will demonstrate this explicitly in the sections that follow). We note that changing the cloud parameterization has a larger net effect than increasing the surface albedo from 0.07 to 0.3, which increased the threshold by about 20 Wm$^{-2}$ \citep{boukrouche2025near}. Previous studies have shown that the choice of cloud scheme can account for an important part of inter-model differences in outputs \citep{boucher2013clouds,yang2019simulations}. Here we draw the same conclusion for intra-model differences in cloud schemes.

The next subsection will explain in more detail the differences in climate regime that the change from a G star to an M star entails.

\subsection{Different climate regimes around M versus G stars}\label{section1}

In Section \ref{section0}, we identified a much smaller planetary albedo and a runaway threshold located at much smaller instellation values around M stars compared to G stars. In this Section, we will show how this is related to the differences in the mean, stable climate regimes resulting from each stellar type.

Here we focus on an instellation of 1300 Wm$^{-2}$, corresponding to a global mean of 325 Wm$^{-2}$. It is the lower bound instellation explored in this work, and it yields an unambiguously stable climate state with both stellar types. The M star yields a surface temperature on average 30~K warmer than the G star. The planetary albedo and clear-sky albedo are both about 15\% smaller.  

We start by showing the  effect of clouds on the climate for each spectrum. It will inform the difference in the resulting climate dynamics that we will see afterward. Table \ref{tab:3} summarizes the net fluxes and the cloud radiative effect $\mathrm{CRE} = (F_\downarrow - F_\uparrow) - (F_{\downarrow,clr} - F_{\uparrow,clr})$, with $F_\downarrow$ and $F_\uparrow$ the downward and upward radiative fluxes, and $F_{\downarrow,clr}$ and $F_{\uparrow,clr}$ the clear-sky counterparts. The longwave and shortwave CRE in both cases are respectively 48 and -215 Wm$^{-2}$ around the G star and 57 and -151 Wm$^{-2}$ around an M star. They have larger magnitudes than those observed on Earth, where the global annual mean longwave and shortwave CRE are approximately 30 and -50 Wm$^{-2}$ respectively \citep{boucher2013clouds}. This means that clouds on a tidally-locked planet can potentially cause even greater climate feedbacks than on Earth. 

\begin{figure}[htb]
\centering
\includegraphics[width=0.49\textwidth]{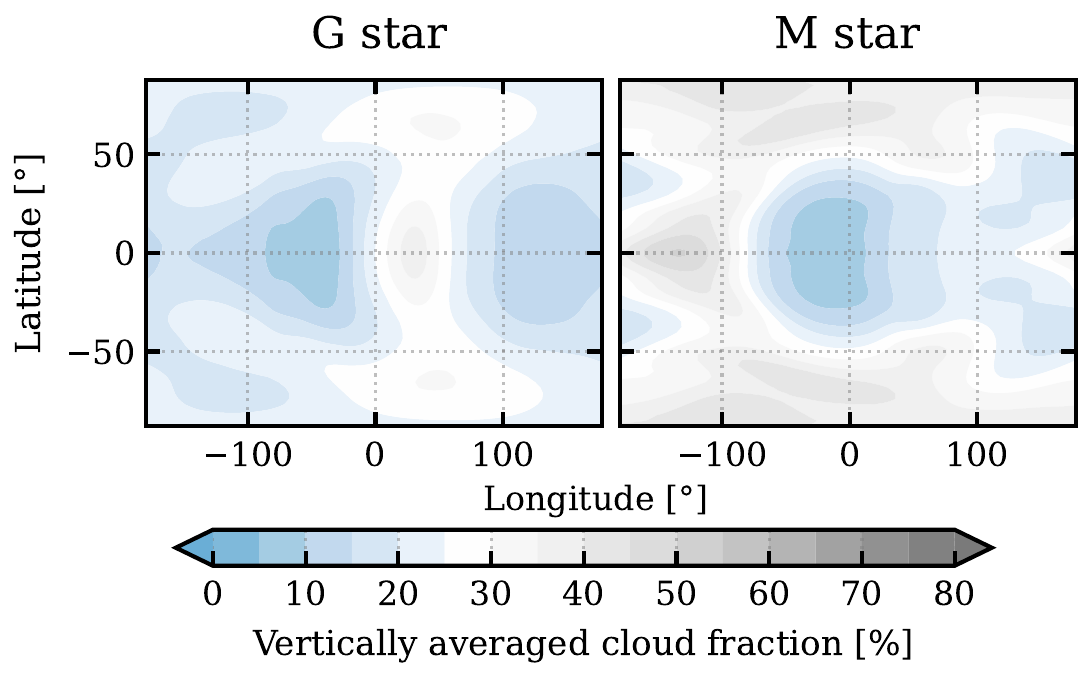} 
\caption{Vertically averaged cloud fraction.}
\label{fig:cf_1300}
\end{figure}

The spatial distribution of cloud cover in the two simulations is shown in Figure~\ref{fig:cf_1300}. The difference is stark: the G star simulation shows substantial tropical cloud cover on the dayside but very little on the nightside, while the M star case shows the opposite---tropical clouds are virtually absent on the dayside but abundant on the nightside. Moreover, the M star simulation has much more higher-latitude clouds in both day- and nightsides than the G star case.

As a result, clouds on the G star planet have a stronger cooling effect globally, because the albedo effect of the dayside clouds dominates over their greenhouse effect while on the nightside, their greenhouse effect remains relatively small, about 20 Wm$^{-2}$ smaller than the global mean longwave CRE on Earth. Around the M star, the albedo effect of dayside clouds is also larger than their greenhouse effect, however the greenhouse effect of the nightside clouds is about four times larger than around the G star due to a higher cloudiness and thickness of the cloud deck on the nightside. This results in a much weaker global cooling effect. 

Our results are in good agreement with the dayside cloud radiative effect shown on Table 4 of \cite{eager2020implications}, using a different model and different cloud parameterizations. However, they find that the greenhouse effect of nightside clouds is negligible, while we find it significant and able to dominate the global net contribution in the case of a cooler star. Indeed, at an instellation of 1400 Wm$^{-2}$, still below the runaway threshold, the global cloud radiative effect becomes positive and reaches 11 Wm$^{-2}$, indicating a strong net global warming effect.

\begin{table}[tbh]
\centering
\begin{tabular}{llllr}
\toprule[\heavyrulewidth]\toprule[\heavyrulewidth]
Unit: Wm$^{-2}$ & Day   & Night & Global \\ \hline
\multicolumn{4}{c}{\textbf{G star}} \\
LW              & -210 & -190 & -200 \\
SW              & 394  & 0     & 197  \\
Total           & 184  & -190 & -3    \\ 
CRE$_{LW}$      & 48   & 10    & 29   \\
CRE$_{SW}$      & -215  & 0     & -108  \\
CRE             & -167  & 10    & -78  \\ \hline
\multicolumn{4}{c}{\textbf{M star}}     \\
LW              & -252 & -227 & -239 \\
SW              & 471  & 0     & 236  \\
Total           & 219  & -227 & -3    \\ 
CRE$_{LW}$      & 57   & 44    & 50  \\
CRE$_{SW}$      & -151  & 0     & -76  \\
CRE             & -94  & 44    & -25   \\
\bottomrule[\heavyrulewidth] 
\end{tabular}
\caption{Table of top-of-atmosphere net (positive downward) fluxes and cloud radiative effect under the instellation of 1300 Wm$^{-2}$.}
\label{tab:3}
\end{table}

\begin{figure}[htb]
\centering
\includegraphics[width=0.49\textwidth]{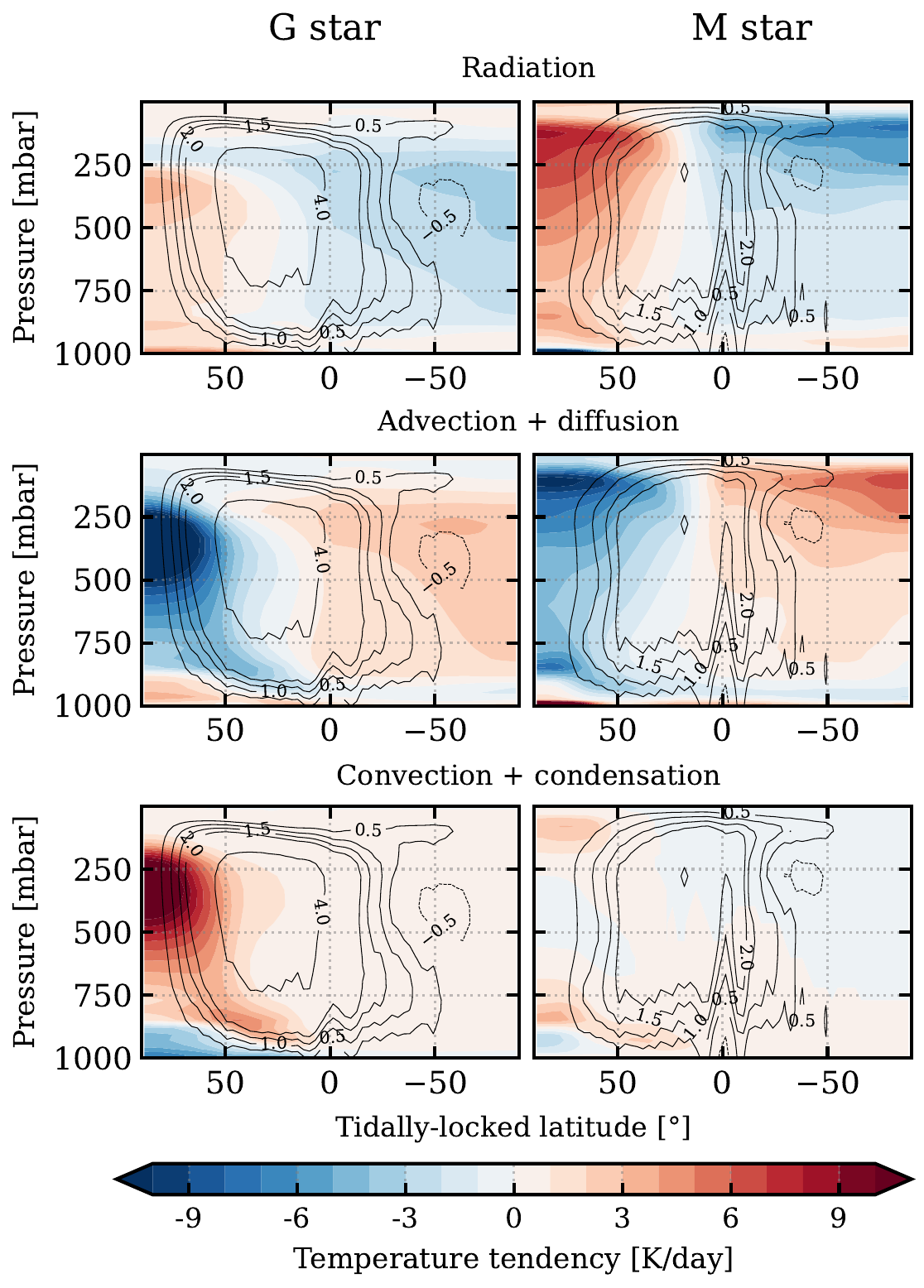} 
\caption{Temperature tendencies in tidally-locked coordinates from simulations using an instellation of 1300 Wm$^{-2}$. The tendencies are averaged over the tidally-locked longitudes. The mass streamfunction in units 10$^{11}$ kg/s is overlayed as contours in the second row, positive clockwise.}
\label{fig:tendencies}
\end{figure}

Figure \ref{fig:tendencies} shows temperature tendencies due to different processes, namely radiative transfer, the sum of advection and other dry processes including diffusion, and moist processes including convection and large-scale condensation. The data are presented using tidally-locked coordinates \citep{koll2015deciphering, hammond2021rotational}. The tidally-locked latitude describes the angle away from the terminator. The tendencies are averaged over the circles described by each angle around the substellar point: the tidally-locked longitude. The left-hand side of each plot is the dayside, and the right-hand side is the nightside. The convective tendency shown in the bottom panels is the temperature change from the parameterized convective relaxation described in Appendix A.3. of \cite{boukrouche2025near}. The tendency due to large-scale condensation in the same panels is the diabatic latent heating or cooling from condensation or evaporation of water. The tendency shown in the middle panels is the residual comprised of advection, which represents horizontal heat transport, and surface fluxes and vertical diffusion which also contribute a temperature tendency in the boundary layer. 

The climate adopts two distinct equilibria around the two stellar types. On the dayside of the G star planet, advection and convection balance each other around the substellar point. 
Radiation gives a smaller contribution; note that it is positive through much of the troposphere, meaning that infrared stellar absorption dominates over longwave cooling. This balance means that dayside convective instability is driven by adiabatic cooling due to mean ascent, rather than by radiative cooling as in conventional radiative-convective equilibrium \citep{jeevanjee2022manabe}. On the nightside, the balance is instead between longwave radiative cooling and advective warming. Around the M star, convective and condensational heating are negligible everywhere. Convection is hampered around the M star, at least partly because the extra infrared stellar heating makes the atmosphere more statically stable compared to the G star case (Figure \ref{fig:appx6}, first panel), as also seen in \citet{eager2020implications}. This results in radiation and advection balancing each other on both sides of the planet. 

In other words, a tidally-locked planet's dayside is in an advective-convective equilibrium under a G star spectrum but in a radiative-advective equilibrium under an M star spectrum. On the nightside however, the planet is in a radiative-advective equilibrium with both stellar spectra.

The fact that convection is still present despite a net atmospheric heating in the dayside of the G star planet highlights the fact that the emergence of convection does not necessarily rely on net radiative cooling of the atmosphere. Rather, it relies on the surface warming being larger than the atmospheric temperature tendency if the latter is positive. A net atmospheric heating will still create instability if it is weaker than the surface warming.

The mass streamfunction is overplotted on the panels of Figure \ref{fig:tendencies}. It is half as strong around the M star because with increased infrared heating, the atmosphere is more stratified. The energy transport from the dayside to the nightside is proportional to the difference in moist static energy between the upper and lower branches of the overturning circulation. In this more strongly stratified atmosphere, the moist static energy contrast is larger than in the G star case where the atmosphere is less statically stable. Therefore, the same amount of energy can be transported with a weaker overturning circulation.

\begin{figure}[h!]
\centering
\begin{minipage}[b]{0.99\columnwidth}
  \centering
  \includegraphics[width=\linewidth]{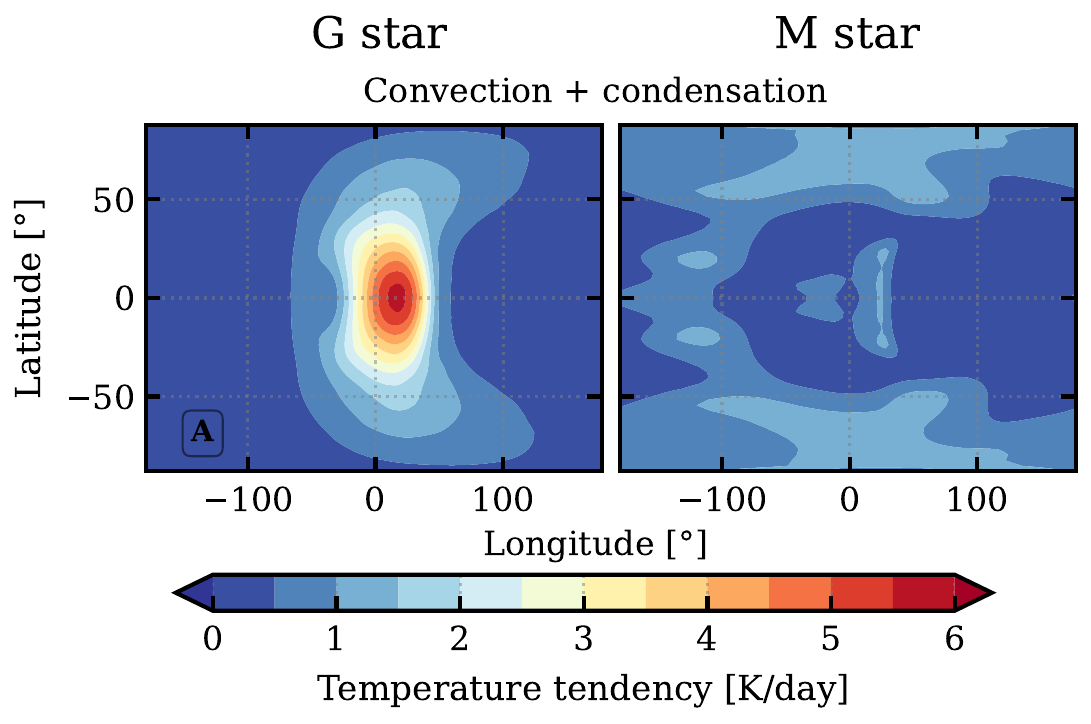}
\end{minipage}
\begin{minipage}[b]{0.99\columnwidth}
  \centering
  \includegraphics[width=\linewidth]{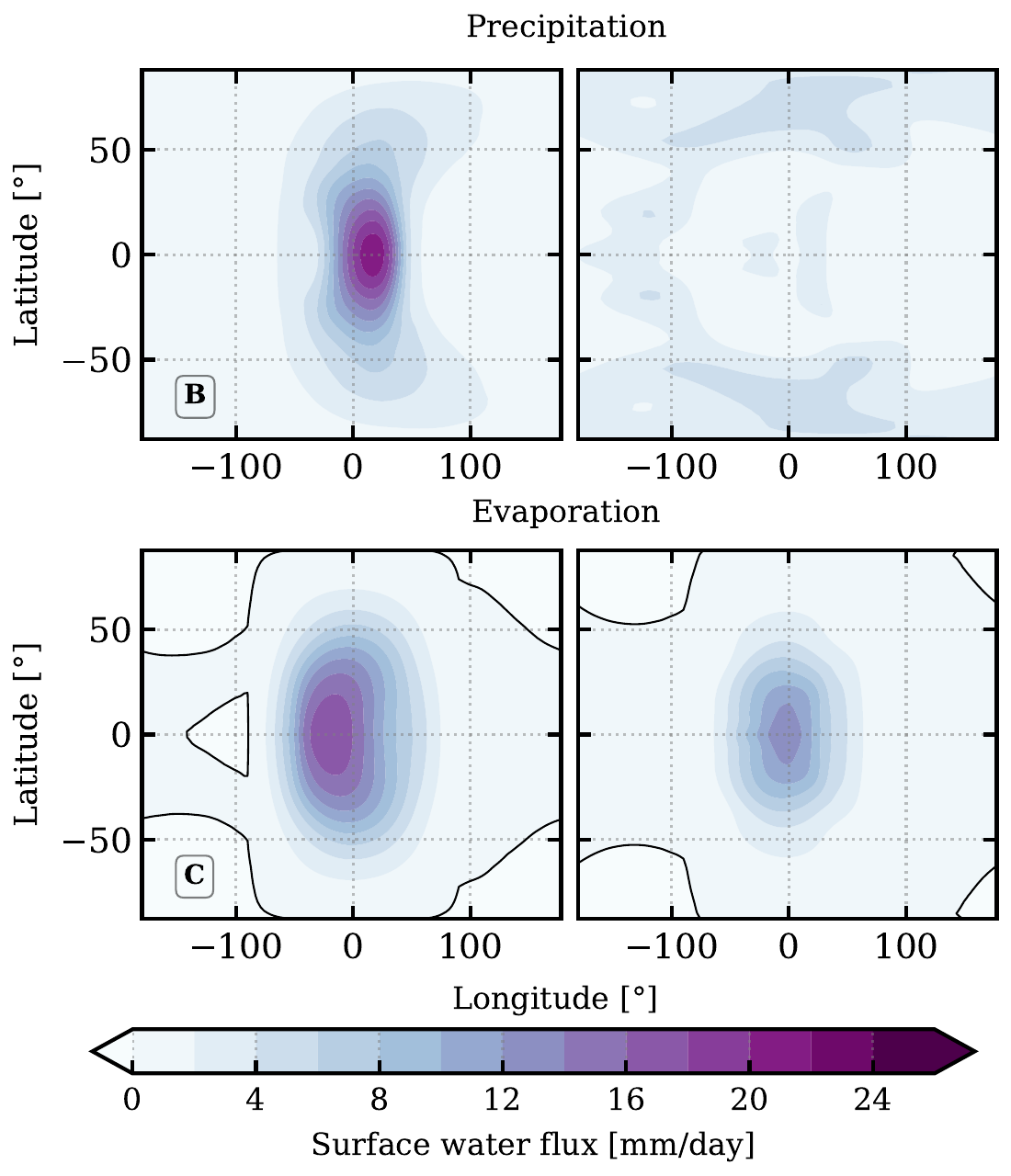}
\end{minipage}

\caption{\textbf{(A)} Pressure-averaged tendencies due to convection and large-scale condensation, \textbf{(B)} surface precipitation and \textbf{(C)} evaporation. Precipitation and evaporation are co-located on the dayside of the G-star planet, whereas precipitation on the M-star planet is dominated by large-scale condensation poleward of 40$\degree$.}
\label{fig:moistprocesses_precip_evap}
\end{figure}

Figure \ref{fig:moistprocesses_precip_evap} shows the temperature tendencies due to convection and large-scale condensation and the associated global surface maps of precipitation and evaporation. Evaporation occurs on the dayside of both G star and M star planets, though with about twice the magnitude in the former case. However, dayside precipitation is much stronger on the G star planet, because dayside convection is sustained. This allows moisture and clouds to be prevalent on the dayside, which maintains a relatively high planetary albedo. On the M star planet, precipitation is very weak where evaporation is present, occurring mostly at latitudes higher than 45$\degree$ due to large-scale condensation. This means that moisture evaporates on the dayside and is transported to the poles and nightside where it can rain out. This results in a much weaker planetary albedo and thus dayside cloud shield. This makes the M star planet more vulnerable to a runaway greenhouse effect.

In this subsection, we have shown how the extra infrared content of the radiation coming from an M star and the resulting difference in energy intake by the atmosphere and clouds yield two qualitatively different climate states. In the next subsection, we explore the climate dynamics transition seen at ISR = 1570 Wm$^{-2}$ around a G star and its equivalent around 1400-1440 Wm$^{-2}$ around an M star, and the moisture and cloud dynamics when the instellation increases up to and beyond the runaway greenhouse instellation threshold.

\subsection{Approaching the runaway greenhouse threshold}\label{section2}

In Section \ref{section0} we identified a fundamental difference in climate response to an increase in instellation between a tidally locked planet orbiting an M star versus a G star. The runaway greenhouse instellation thresholds were found at 1450$\pm$10 Wm$^{-2}$ around the M star and 1910$\pm$10 Wm$^{-2}$ around the G star. The threshold estimates for the M star are unchanged whether we use the spectrum of Teegarden's Star or TRAPPIST-1 within our uncertainty of 20 Wm$^{-2}$. The G-star clear-sky albedo trend on Figure \ref{fig:palbedo_vs_ISR} also showed an abrupt jump due to an increase in outgoing shortwave radiation. In this Section, we will show how this jump points to a climate transition affecting both G-star and M-star planets before their respective runaway thresholds are reached.

\begin{figure}[htb]
\centering
\includegraphics[width=0.49\textwidth]{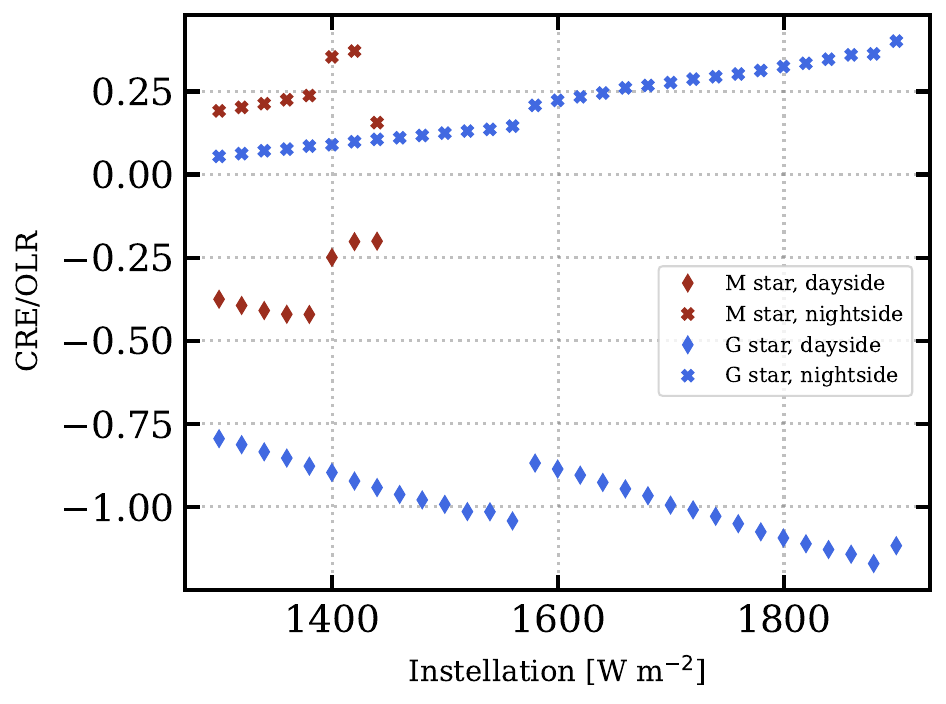} 
\caption{Cloud radiative effect normalized by the outgoing longwave radiation.}
\label{fig:CRE_norm}
\end{figure}

\begin{figure*}[htb]
\centering
\includegraphics[width=0.99\textwidth]{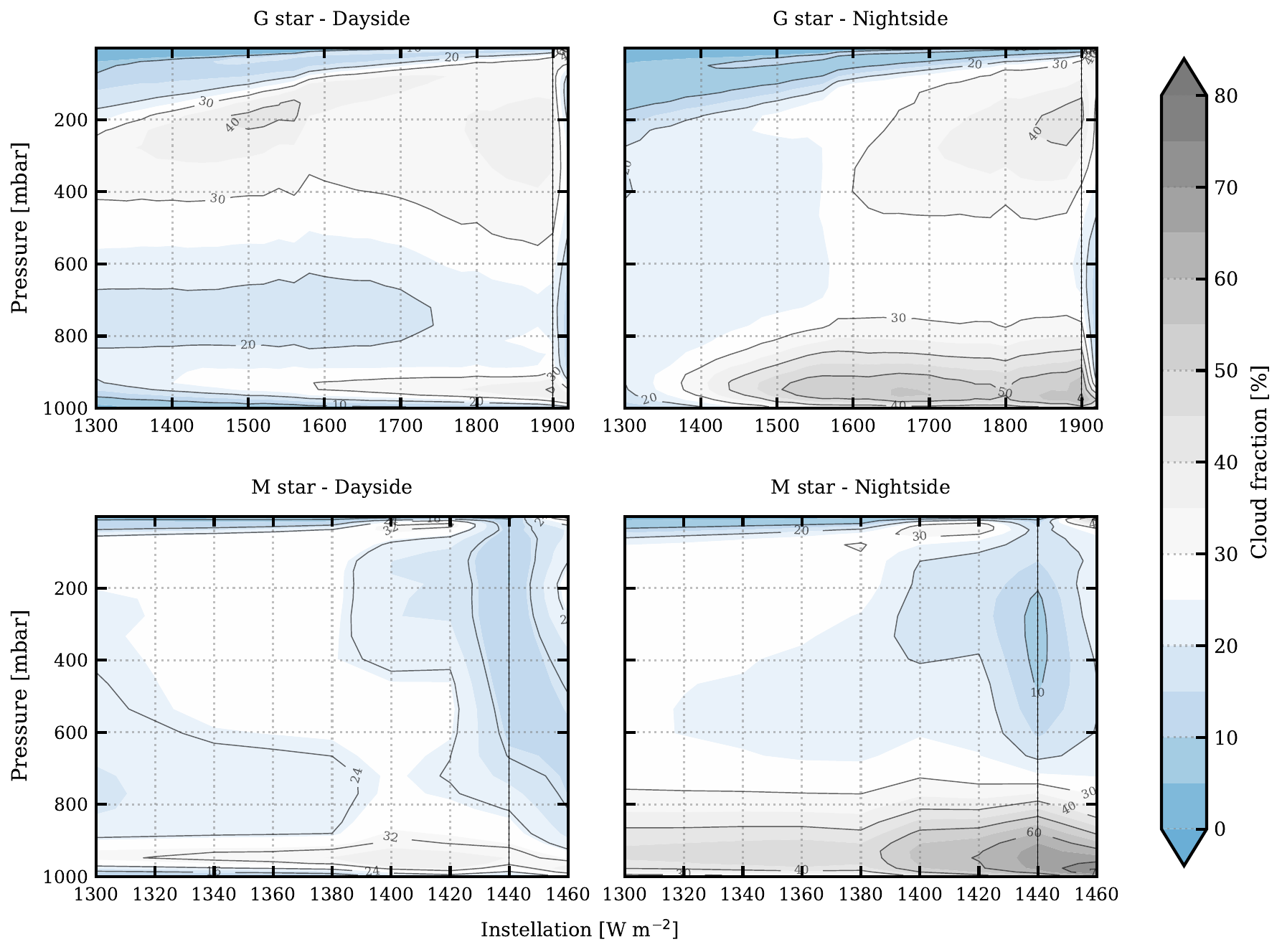} 
\caption{Cloud fraction across the full instellation range. The runaway greenhouse threshold is located between the black vertical line and the right edge of the plot.}
\label{fig:CF_vs_ISR}
\end{figure*}

Figures \ref{fig:CRE_norm} and \ref{fig:CF_vs_ISR} show how the cloud radiative effect and cloud fraction evolve with increasing instellation. Figure \ref{fig:CRE_norm} shows the total cloud radiative effect averaged over the dayside and nightside, normalized by the day- and night-mean OLR to remove the degeneracy between cloud and OLR changes. Figure \ref{fig:CF_vs_ISR} shows the vertically resolved cloud fraction averaged over the dayside and nightside. Both stellar types yield increasing cloud greenhouse effect especially on the nightside, indicating increasing cloudiness and optical depth. The albedo effect of dayside clouds increases until we get close to the inner edge, which is consistent with Figure \ref{fig:palbedo_vs_ISR}. The concentration of high and low clouds on the nightside with both stellar spectra, before the runaway threshold, is reminiscent of the cloud blanketing effect \citep{turbet2021day} where a covering of high nightside clouds can prevent thermal cooling to space and exacerbate warming.

\begin{figure*}[htb]
\centering
\includegraphics[width=1.0\textwidth]{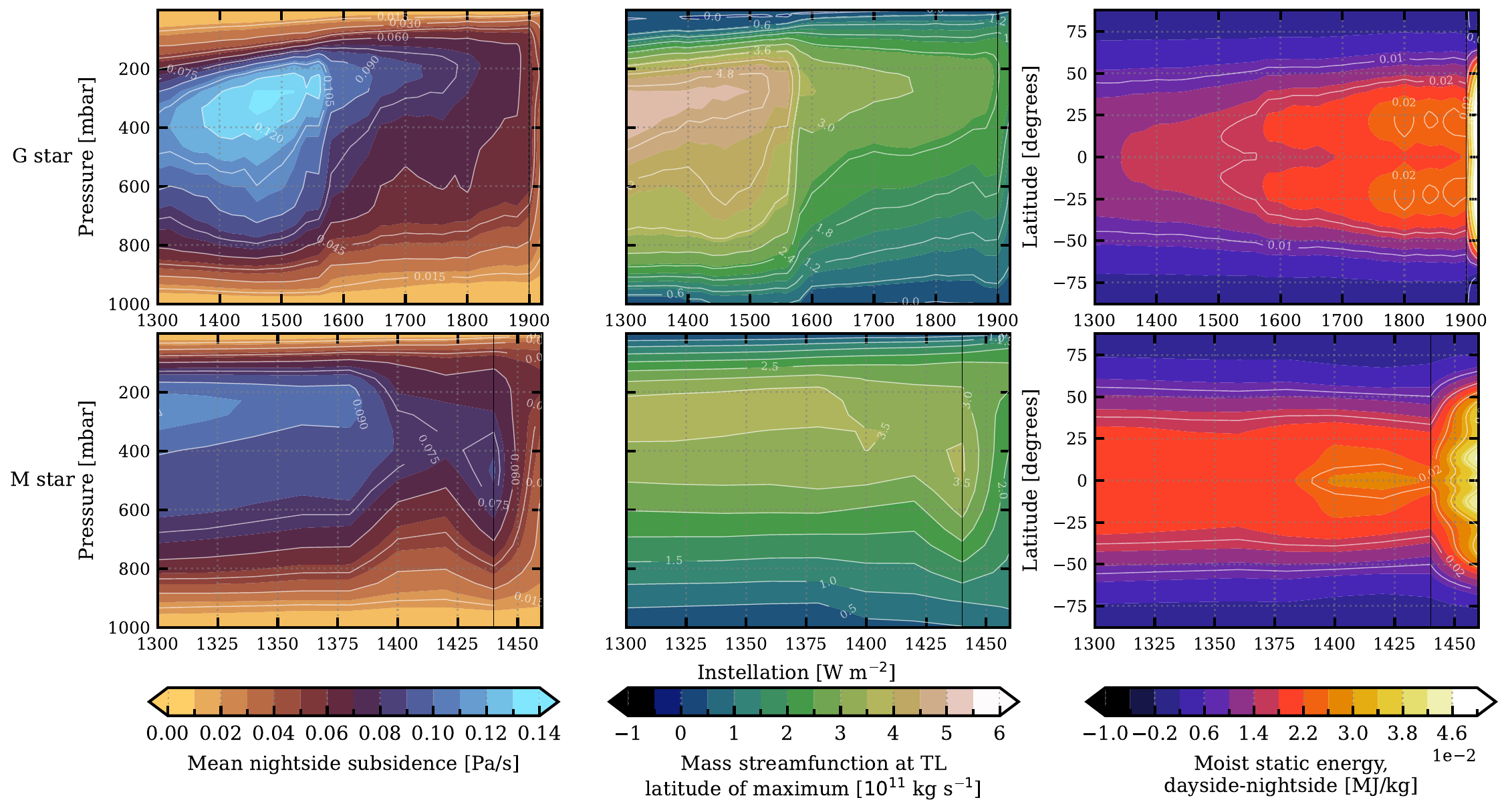} 
\caption{Vertical velocity (positive downward), mass streamfunction taken at the tidally-locked latitude where it is maximum, and day-night contrast in moist static energy, across the full range of instellations. The runaway greenhouse threshold is located between the black vertical line and the right edge of the plot.}
\label{fig:U_PSI_MSE}
\end{figure*}

The overturning circulation is key in understanding why the nightside becomes covered by clouds. To characterize the strength of the nightside descending branch, we compute the area-weighted mean subsidence,

\begin{equation}
<\omega>_\downarrow = \frac{\int_{\mathrm{night}}{\omega H(\omega)dA}}{\int_{\mathrm{night}}{H(\omega)dA}},
\end{equation}
where $\omega$ is the vertical wind velocity defined to be positive downward and $H$ is the Heaviside function selecting only downward motion. The averaging is therefore restricted to regions of downward motion ($\omega > 0$) on the nightside, yielding a measure of the mean strength of the descending branch independent of its horizontal extent.
The result is shown in the left-hand panel of Figure \ref{fig:U_PSI_MSE}. The descending branch on the nightside of the M star planet remains weak relative to the G star planet up to the runaway threshold, but weakens significantly around 1400 Wm$^{-2}$, which coincides with a higher boundary layer cloudiness on the nightside seen in Figure \ref{fig:CF_vs_ISR}. 
The central panel of Figure \ref{fig:U_PSI_MSE} shows the mass streamfunction evaluated at the tidally-locked latitude where it is maximum. Across the range of instellation explored, the tidally-locked latitude where this maximum is located moves toward the terminator across four grid points. The streamfunction around the M star starts to decrease around 1400 Wm$^{-2}$. Around the G star, this regime transition occurs around ISR = 1570 Wm$^{-2}$, still relatively far from the runaway threshold.
In both cases, the day-night difference in moist static energy increases, indicating decreasing efficiency in heat and moisture redistribution. This transition is accompanied by an increase in temperature, evaporation of water, and Rayleigh scattering from the resulting vapor. This causes the increase in clear-sky planetary albedo seen in Figure \ref{fig:palbedo_vs_ISR}.

Dynamical transitions that involve a weakening of the overturning circulation with increasing instellation were identified in different contexts \citep{shell2004abrupt,komacek2016atmospheric}. Here we find a transition which some qualitative similarities. There is a narrow range of instellation values, within 20 Wm$^{-2}$, where this threshold lies, separate to and perhaps as sharp as the runaway greenhouse threshold.

The last stable M star simulation at ISR = 1440 Wm$^{-2}$ is an outlier. It is colder than the previous two simulations as seen on panels B and C of Figure \ref{fig:palbedo_vs_ISR}. Figure \ref{fig:U_PSI_MSE} shows a sudden increase of the overturning circulation strength and nightside subsidence at this instellation, which clears out the cloud around 400 mbar on the nightside of Figure \ref{fig:CF_vs_ISR}. The reasons for this behavior remain unclear and require further investigation.

The descending branch of the overturning circulation advects dry upper-tropospheric air downwards and therefore has a drying effect on nightside air. With a strong overturning circulation, the nightside can be kept dry and relatively cloud-free, so it can more efficiently radiate to space. After the overturning circulation weakens, the drying effect of the descending branch also weakens, and moisture can accumulate on the nightside and increase cloudiness. The increased greenhouse effect on the nightside reduces thermal cooling to space, which results in a much warmer climate and can potentially push the planet into a runaway greenhouse effect. This collapse of the overturning circulation therefore hampers habitability by driving the increase in nightside cloudiness. This process occurs around both G and M stars, at different thresholds of instellation because of the difference in spectra explored in Section \ref{section1}.

\section{Discussion} \label{sec:discussion}
\subsection{On the impact of the spectral energy distribution on habitability}

The G star spectrum was used here as an illustrative tool, given that the likelihood of a planet tidally locked in the habitable zone of a G star is low. Indeed, for Earth-like planets orbiting G stars, the runaway greenhouse threshold corresponds to an orbital distance of approximately 0.93-0.97 AU \citep{Leconte2013,kopparapu2014habitable}, which lies far beyond the tidal-locking radius, which is estimated in the case of the Earth at around 0.46 AU \citep{kasting1993habitable,leconte2015asynchronous}.

The extra infrared contribution of the SED of an M star is the start of a causal chain that ends up making any exoplanet orbiting them much more vulnerable to a runaway greenhouse effect and shifting the inner edge of the habitable zone outward by more than 300 Wm$^{-2}$.

Around the M star, the first step in the causal chain is the increased absorption of infrared radiation by the atmosphere. \cite{yang2019simulations} pointed out that this decreases the planetary albedo, as we have seen. This direct atmospheric heating reduces the dayside temperature lapse rate, which stabilizes the atmosphere against convection, as noted by \citet{eager2020implications}. That study found that dayside convection was indeed inhibited around M stars. In our simulations, dayside convection is entirely suppressed, irrespective of surface albedo. Since this suppression is caused by absorption of the infrared portion of the incoming stellar radiation, it is sensitive to the effective temperature of the star; the colder the star, the more convection is suppressed.

Suppressed dayside convection in the M star case has two consequences. One is that dayside cloudiness is sparse and confined largely to higher latitudes. This keeps planetary albedo low and enhances stellar energy input into the planet. The other is that dayside precipitation is weak, so much of the water evaporated on the dayside is advected into the nightside where it can condense to form clouds. This increases the opacity of the nightside atmosphere and raises the planet's overall greenhouse effect.
Meanwhile under the light of a G star, both convection and strong precipitation occur on the dayside. Dayside clouds can therefore be sustained, increasing the planetary albedo which yields the dayside cloud shielding effect proposed by \cite{yang2013stabilizing}, and less moisture is carried to the nightside.

The resulting impact on habitability is significant. The reduced dayside albedo and enhanced greenhouse effect on the nightside of M star planets yields a higher surface temperature at given instellation and a much lower runaway threshold relative to G star planets.

\subsection{On the impact of the overturning circulation on habitability}

As we increase the instellation, there comes a point when the climate goes through a climate transition before the runaway greenhouse instellation threshold. Before the transition, the atmosphere transports energy mainly through the overturning circulation, where air rises on the dayside and descends on the nightside \citep{hammond2021rotational}. Around a G star, dayside convection maintains relatively weak stratification and a strong ascending branch; the drying effect from the descending branch prevents moisture from accumulating on the nightside and clouds from building up. Around an M star, with strong stellar absorption and no convection on the dayside, the overturning circulation is weaker and so is the descending branch. The nightside is therefore cloudier than it is around the G star. 

The transition, located around 1570 Wm$^{-2}$ for the G star and 1400 Wm$^{-2}$ for the M star with the parameterizations used in this work, brings a sudden reduction of the overturning circulation. This drop in overturning strength reduces subsidence drying and increases cloudiness on the nightside, with cloud decks thickening near the surface as well as at the top of the troposphere. With a weaker overturning circulation, the heat redistribution efficiency drops as we increase the instellation (see Fig. \ref{fig:appx7}). 

Throughout the increase in instellation, the stratification of the atmosphere increases, which is also consistent with a weakening of the overturning circulation. The nightside blanketing by clouds increases surface and atmospheric temperature by reducing thermal cooling to space, and the overturning circulation is a key mechanism in preserving this thermal cooling. 

The dynamical transition occurs at lower instellation values than the runaway instellation threshold, indicating that habitability may be significantly altered before the planet passes beyond the inner edge of its habitable zone. \cite{turbet2021day} obtained a similar end-result in the post-runaway pure steam regime where water vapor absorption on the dayside increased temperatures enough to prevent condensation, leading to a sequestration of condensible moisture on the nightside. In our case, the blanketing of the nightside occurs in a temperate atmosphere whose overturning circulation weakens given enough incoming stellar radiation.

Different climate transitions between two theoretically habitable states on terrestrial planets have been suggested by previous studies. \cite{wolf2017constraints} identified four climate regimes - snowball, waterbelt, temperate, and moist greenhouse - with abrupt transitions between them. \cite{sergeev2022bistability} suggested the presence of a hysteretic bistability between a single strong equatorial jet with a large day-night temperature contrast, and two mid-latitude jets with a weak day-night temperature contrast. The transition identified in this work appears to be distinct from these previously reported cases. The sudden increase in zonal-mean superrotating winds that accompany the transition (Fig. \ref{fig:appx8}) is reminiscent of the wave-jet resonance bifurcation identified in prior work \citep{herbert2020atmospheric}, but further work is necessary to elucidate the dynamics of this transition.

\section{Conclusions} \label{sec:conclusion}

We have explored the influence of the stellar spectrum on the climate regimes of tidally locked planets orbiting M stars. This was achieved by comparing simulations of tidally locked planets with illustrative simulations that use a G star spectrum instead. Our comparison of these cases focussed on the differences in heat and moisture transport that arise due to altering the stellar spectrum alone.

We found that the dayside cloud shielding is effective in extending the width of the habitable zone inward \citep{yang2013stabilizing}, but if the incoming stellar flux is shifted enough toward the infrared, the increased static stability of the atmosphere will significantly weaken it.

A larger absorption of infrared instellation by water vapor leads to direct atmospheric warming and decreased planetary albedo \citep{yang2019simulations}. This increases the static stability and weakens dayside convection as pointed out by \cite{eager2020implications}. 

We found a nightside cloud blanketing effect similar to the one shown by \cite{turbet2021day}, but instead of a post-runaway pure steam atmosphere where dayside water vapor absorption restricts cloud formation to the nightside, in our case it is operating in a temperate climate where the descending branch of the overturning circulation weakens given enough stellar forcing. 

We showed that purely due to the difference in stellar spectrum, the M star planet is in radiative-advective equilibrium on its dayside while the G star planet's dayside remains in advective-convective equilibrium. This results in drastically different dynamics, where moisture can evaporate and precipitate on the dayside under a G star, but around an M star precipitation occurs mainly on the nightside and poles. 

We have also identified a dynamical transition in which the overturning circulation, key in maintaining nightside thermal cooling and temperate surface temperatures, is sharply reduced given sufficient stellar flux. This occurs at a lower instellation than is needed to trigger the runaway greenhouse effect, suggesting that habitability can be hampered while the planet is still in its theoretical habitable zone. This transition is worthy of more detailed exploration with different cloud parameterizations.

\acknowledgements
The authors thank Prof. Markus Janson, Prof. Thorsten Mauristen, and Prof. Joao Mendonca for useful insights, and Dr. Daniel Williams for technical support.

These computations were enabled by resources provided by the National Academic Infrastructure for Supercomputing in Sweden (NAISS), partially funded by the Swedish Research Council through grant agreement no. 2022-06725. This work was also supported by an interdisciplinary postdoctoral fellowship issued by the Section for Mathematics and Physics at Stockholm University. NTL is supported by a Leverhulme Trust Early Career Fellowship (ECF-2025-088). 

\newpage
\textit{Software:} \textsc{numpy} \citep{numpy:2020}, \textsc{scipy} \citep{scipy:2001}, \textsc{matplotlib} \citep{matplotlib:2007}, \textsc{socrates} \citep{edwards1996socrates}, \textsc{xarray} \citep{hoyer2017xarray}

\vspace{4cm}
\bibliography{references}{}
\bibliographystyle{aasjournal}

\appendix
\renewcommand{\thefigure}{A.\arabic{figure}} 
\setcounter{figure}{0} 

\begin{figure}[htb]
\centering
\includegraphics[width=0.80\textwidth]{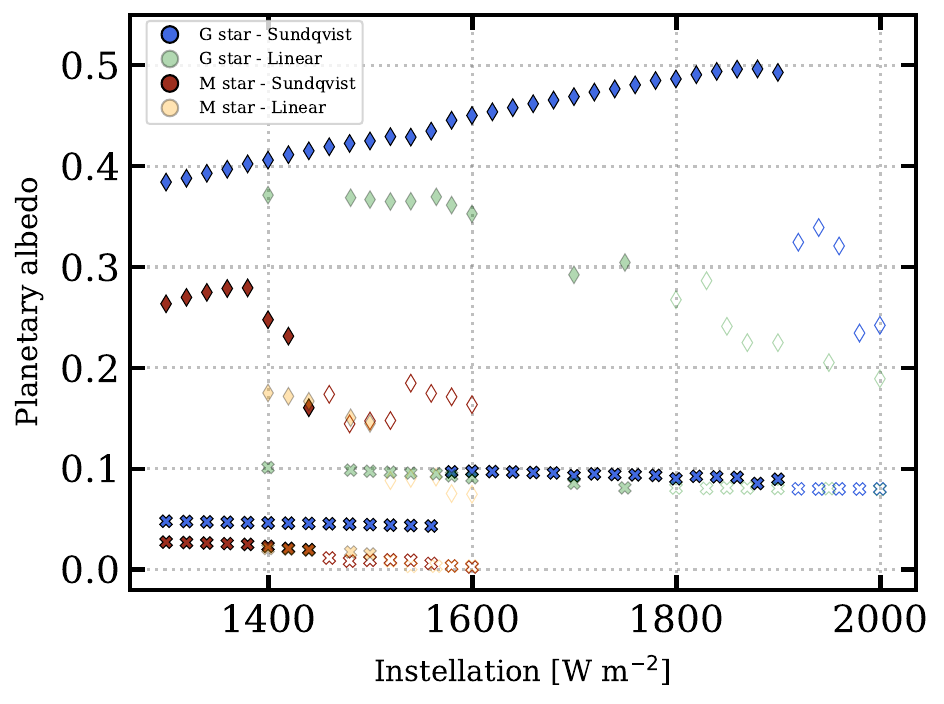} 
\caption{Planetary albedo as a function of instellation as in Figure \ref{fig:palbedo_vs_ISR}, comparing the linear and Sundqvist cloud parameterizations. Diamonds and crosses represent all-sky and clear-sky albedos respectively. The empty markers are runaway simulations which never reached equilibrium.}
\label{fig:appx1}
\end{figure}

Figure \ref{fig:appx1} reproduces the global mean planetary albedo as a function of instellation using the Sundqvist cloud scheme and overlays the ones corresponding to the linear cloud scheme. 

\begin{figure}[htb]
\centering
\includegraphics[width=0.68\textwidth]{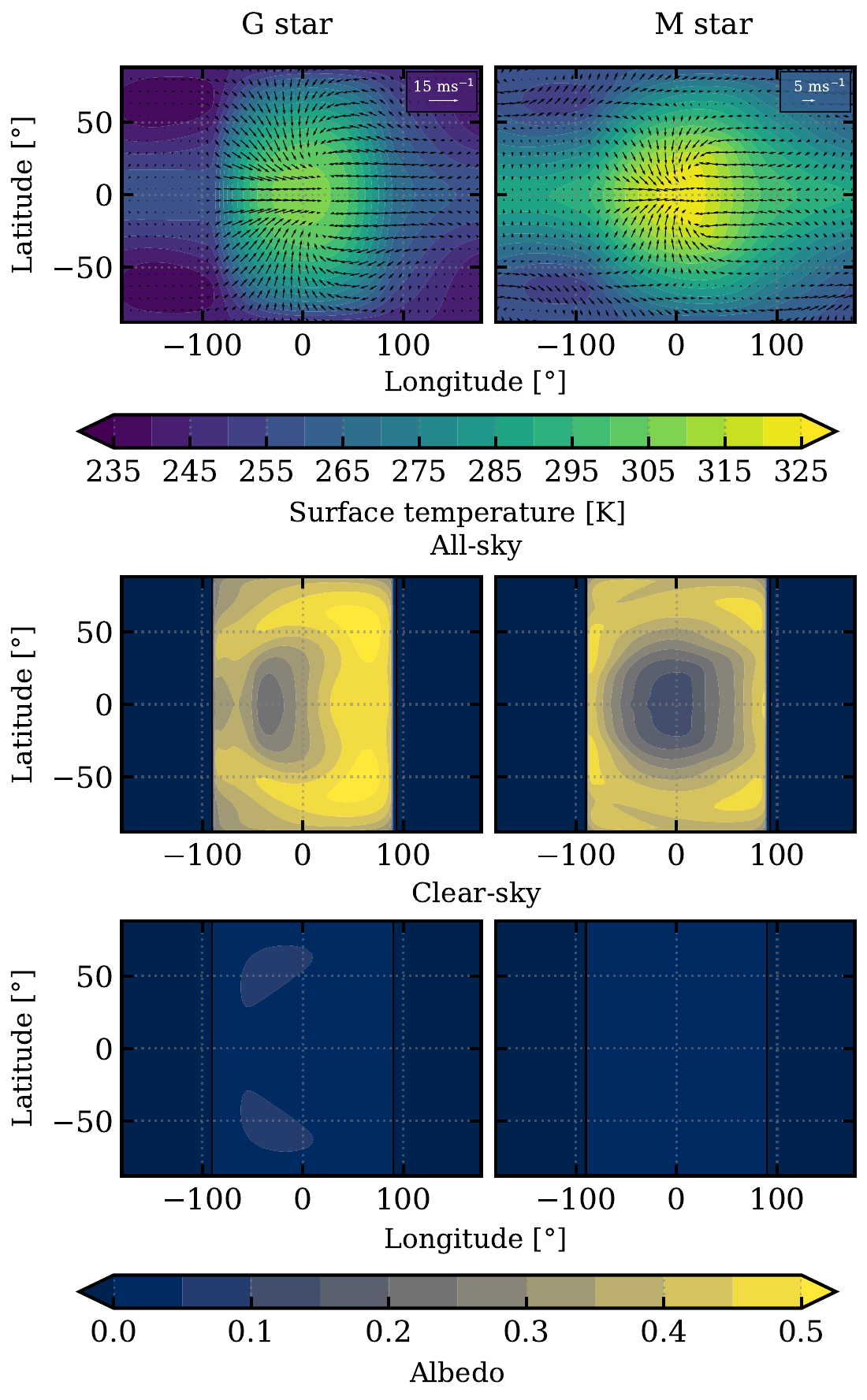} 
\caption{Latitude-longitude maps of surface temperature and planetary albedo using an instellation of 1300 Wm$^{-2}$. All else being equal, a G star yields a cooler surface and higher albedo than an M star, with and without clouds, and in particular about 15\% more dayside reflection.}
\label{fig:appx2}
\end{figure}

\newpage
Figure \ref{fig:appx2} shows latitude-longitude maps of surface temperature and planetary albedo, using an instellation of 1300  Wm$^-2$ and the Sundqvist cloud scheme.

\begin{figure}[htb]
\centering
\includegraphics[width=0.75\textwidth]{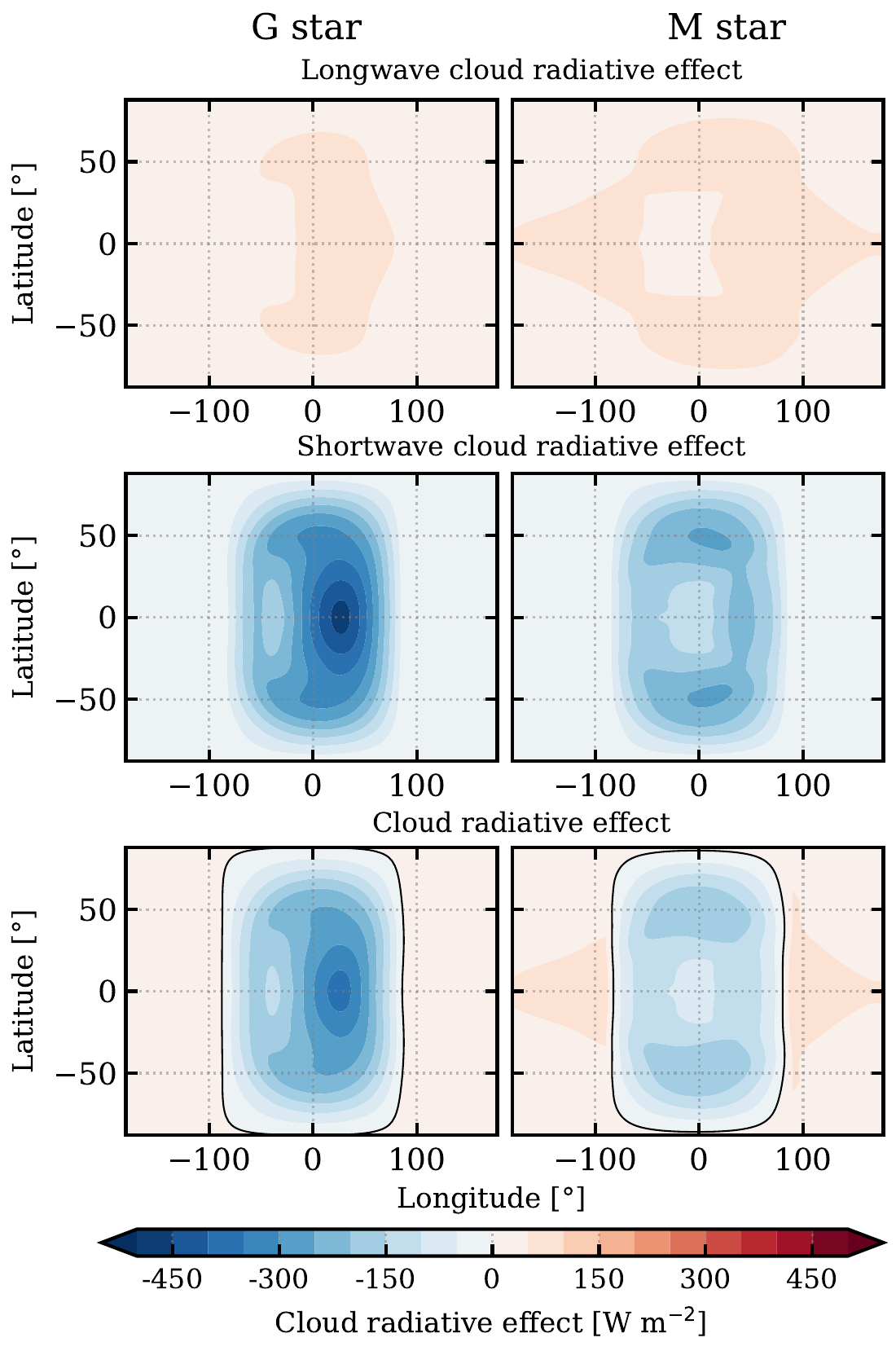} 
\caption{Cloud radiative effect with ISR = 1300 Wm$^-2$. The corresponding dayside, nightside, and global averages are recorded in Table \ref{tab:3}.}
\label{fig:appx3}
\end{figure}

\newpage
Figure \ref{fig:appx3} shows the cloud radiative effect of the G-star and M-star simulations using an instellation of 1300  Wm$^-2$ and the Sundqvist cloud scheme. The pattern and magnitude are very similar using the linear cloud scheme.

\begin{figure}[htb]
\centering
\includegraphics[width=0.75\textwidth]{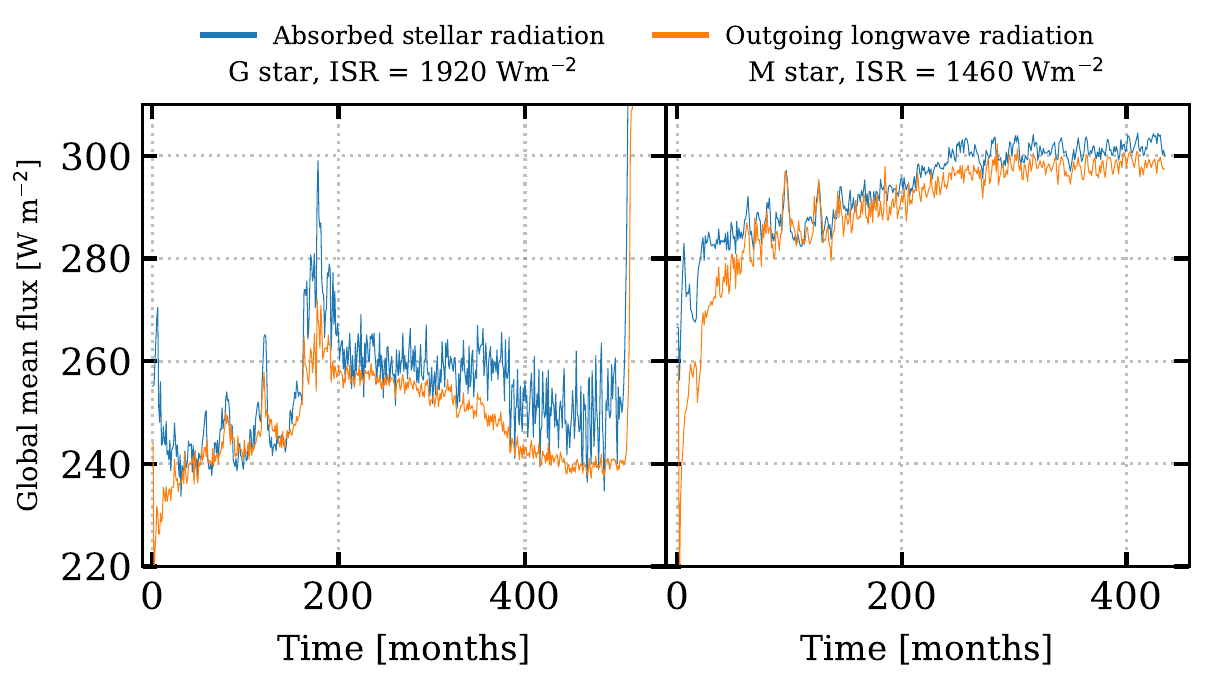} 
\caption{Time series of the top-of-atmosphere outgoing and absorbed fluxes. The M star planet transitions into a runaway greenhouse state with an ISR between 1440 and 1460 Wm$^{-2}$. At 1460 Wm$^{-2}$, it never reaches an equilibrium. The G star planet requires an ISR between 1900 and 1920 Wm$^{-2}$.}
\label{fig:appx4}
\end{figure}

Figure \ref{fig:appx4} shows the timeseries of the top-of-atmosphere energy budget of the first G and M star simulations beyond the runaway greenhouse threshold.

\begin{figure}[htb]
\centering
\includegraphics[width=0.63\textwidth]{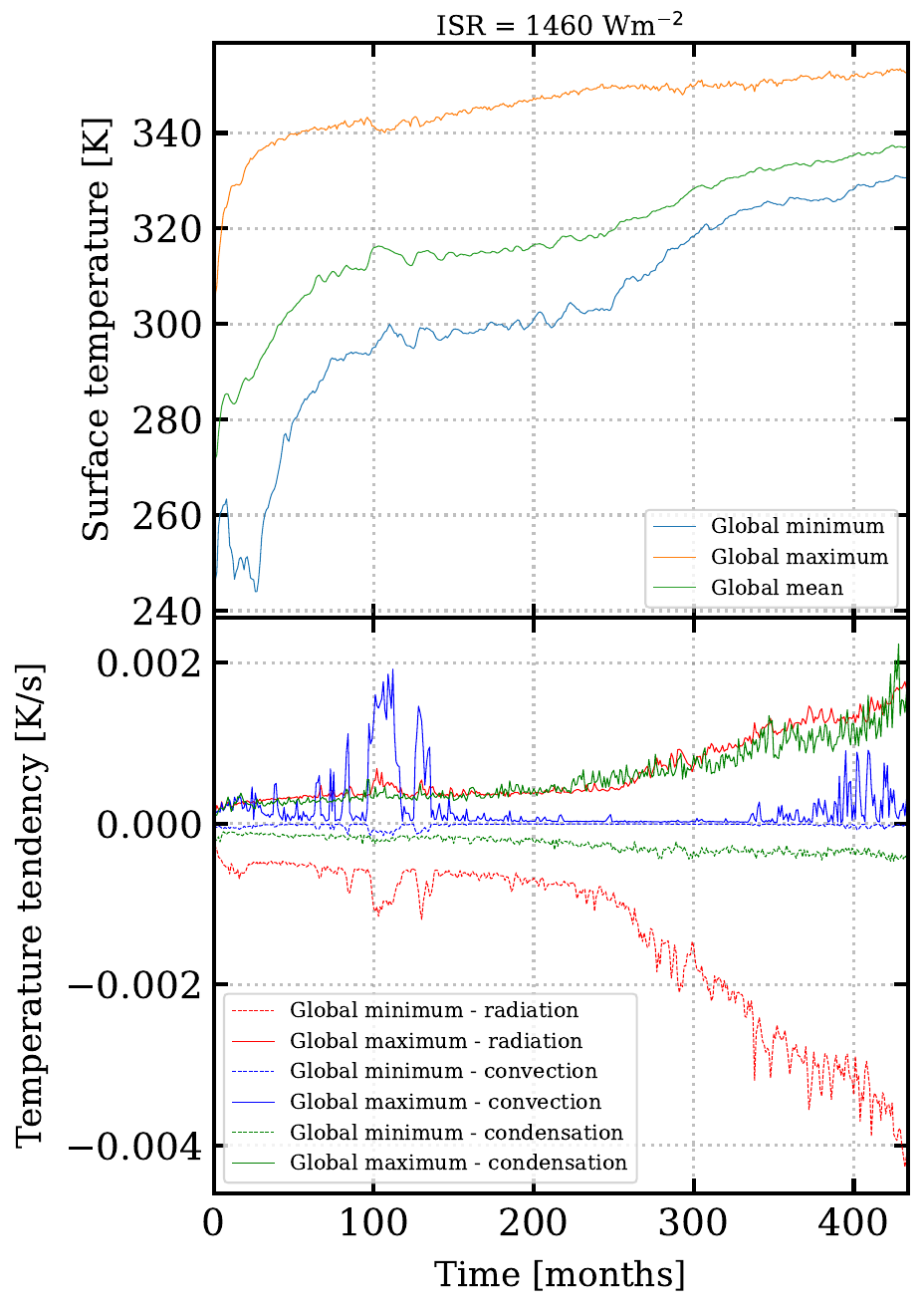} 
\caption{Time series from the simulation using the M star spectrum with ISR = 1460 Wm$^-2$. \textbf{(Top)} Global minimum, average, and maximum surface temperature. \textbf{(Bottom)} Temperature tendency due to radiation, convection, and condensation.}
\label{fig:appx5}
\end{figure}

\newpage
Figure \ref{fig:appx5} shows the evolution of the surface temperature and temperature tendencies of the M-star simulation using an instellation of 1460  Wm$^-2$ and the Sundqvist cloud scheme. This simulation does not converge because it is beyond the runaway greenhouse instellation threshold.

\begin{figure}[htb]
\centering
\includegraphics[width=0.95\textwidth]{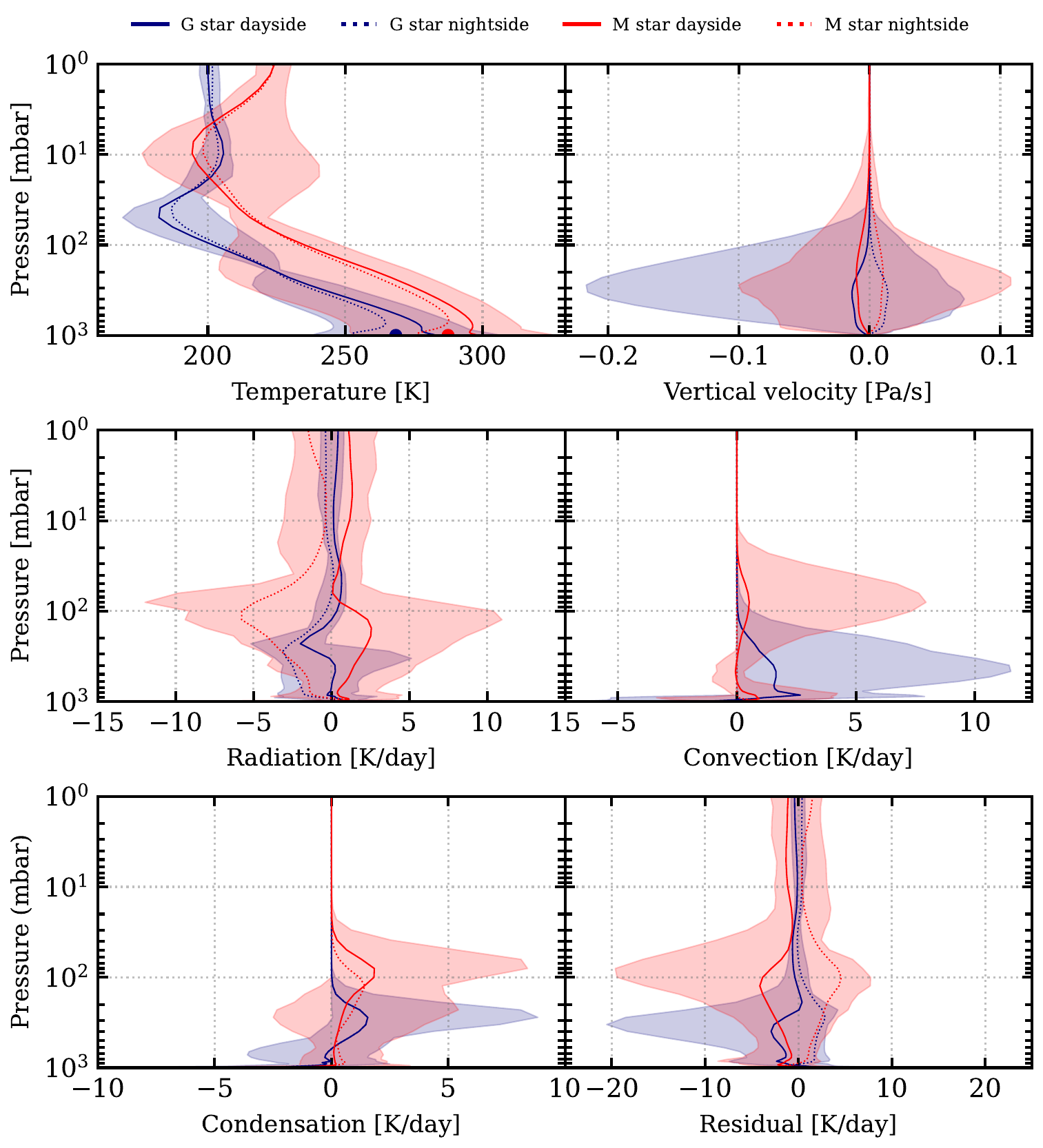} 
\caption{Temperature, vertical velocity (positive downward) and temperature tendencies averaged over the dayside and nightside, with ISR = 1300 Wm$^-2$. The global mean surface temperatures are shown as circles in the first panel. The shaded areas show the range between the global minimum and maximum of each quantity.}
\label{fig:appx6}
\end{figure}

\newpage
Figure \ref{fig:appx6} shows the global mean vertical profiles and associated spreads of temperature, vertical wind velocity, and temperature tendencies of the G-star and M-star simulations using an instellation of 1300  Wm$^-2$ and the Sundqvist cloud scheme.

\begin{figure}[htb]
\centering
\includegraphics[width=0.63\textwidth]{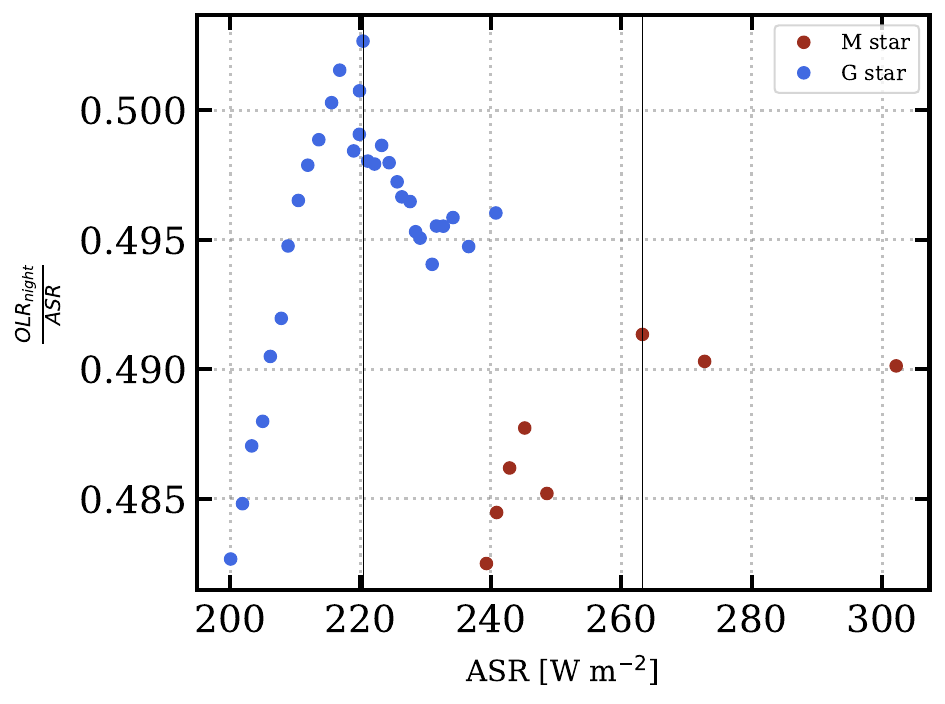} 
\caption{Nightside mean OLR divided by the dayside mean ASR as a function of the global mean ASR. This represents the heat redistribution efficiency. The vertical lines indicate where the transition from strong to weak overturning circulation occurs.}
\label{fig:appx7}
\end{figure}

\newpage
Figure \ref{fig:appx7} shows the heat redistribution efficiency for the series of simulations using the Sundqvist cloud scheme. 

\begin{figure}[htb]
\centering
\includegraphics[width=0.80\textwidth]{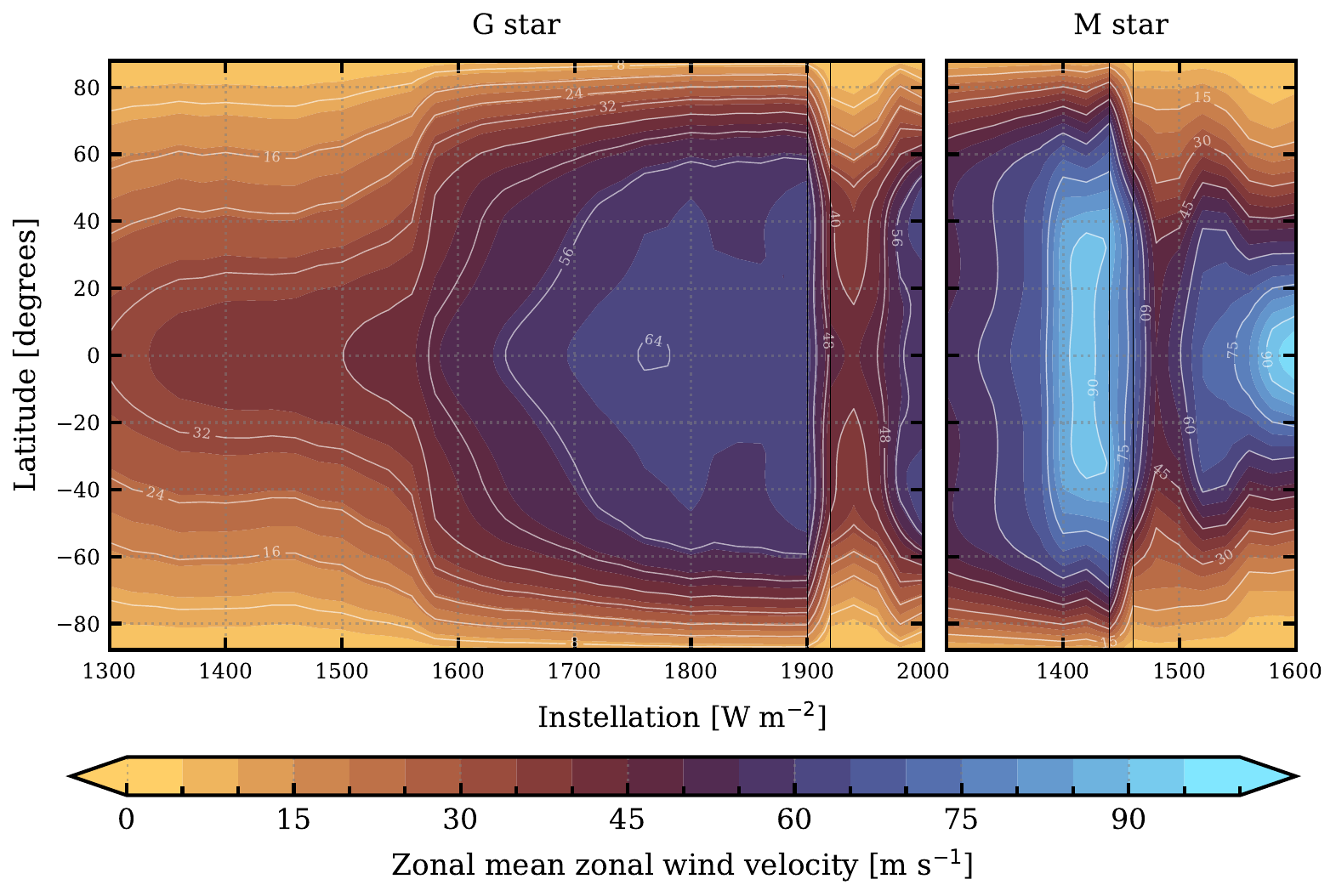} 
\caption{Zonal mean zonal wind, showing the strengthening of the zonal jet as the overturning circulation weakens.}
\label{fig:appx8}
\end{figure}

Figure \ref{fig:appx8} shows the zonal wind velocity averaged over longitudes for the series of simulations using the Sundqvist cloud scheme.

\end{document}